\pdfoutput=1
\documentclass[preprint]{nature}

\usepackage[utf8]{inputenc}
\usepackage{textcomp}
\DeclareUnicodeCharacter{2009}{\,}
\usepackage{comment}
\usepackage{graphicx}%
\usepackage{multirow}%
\usepackage{amsmath,amssymb,amsfonts}%
\usepackage{amsthm}%
\usepackage{mathrsfs}%
\usepackage[title]{appendix}%
\usepackage{xcolor}%
\usepackage{textcomp}%
\usepackage{manyfoot}%
\usepackage{booktabs}%
\usepackage{algorithm}%
\usepackage{algorithmicx}%
\usepackage{algpseudocode}%
\usepackage{float}
\usepackage{caption}
\usepackage{listings}%
\usepackage{color}
\usepackage[10pt]{moresize}
\usepackage{amscd}
\usepackage{enumerate}
\usepackage{epsfig}
\usepackage{subfigure}
\usepackage{bm}
\usepackage[percent]{overpic}
\usepackage{graphics}
\usepackage{adjustbox}
\usepackage{braket}
\usepackage{caption}
\DeclareCaptionLabelSeparator{bar}{\space\textbar\space}
\usepackage{epstopdf}
\usepackage{dcolumn}
\usepackage[colorlinks=true,citecolor=blue,urlcolor=black]{hyperref}
\makeatletter
\renewenvironment{table}[1][tbp]{\@float{table}[#1]}{\end@float}
\makeatother
\begin{document}

\title{Dual-band gigahertz-clocked quantum key distribution \\with quantum-dot single-photon sources}

\author{\mbox{Koray~Kaymazlar$^{1,\#}$}, \mbox{Mareike~Schmitz$^{1,\#}$}, \mbox{Robert~Behrends$^{1}$}, \mbox{Lucas~Rickert$^{1\dagger}$}, \mbox{Felix~Scheunemann$^{1}$}, \mbox{Martin~v.~Helversen$^{1\dagger\dagger}$}, \mbox{Hanqing~Liu$^{2,3}$}, \mbox{Shulun~Li$^{2,3}$}, \mbox{Haiqiao~Ni$^{2,3}$}, \mbox{Jochen~Kaupp$^{4,5}$}, \mbox{Yorick~Reum$^{4,5}$}, \mbox{Tobias~Huber-Loyola$^{4,6}$}, \mbox{Sven~Höfling$^{4,5}$}, \mbox{Andreas~Pfenning$^{4,5}$}, \mbox{Zhichuan~Niu$^{2,3,7}$}, \mbox{Tobias~Heindel$^{8\ast}$}}
\maketitle

\begin{affiliations}
	\item Institute of Physics and Astronomy, Technical University of Berlin, 10623 Berlin, Germany
	\item State Key Laboratory of Optoelectronic Materials and Devices, Institute of Semiconductors, Chinese Academy of Sciences, Beijing, 100083, China
    \item Center of Materials Science and Optoelectronics Engineering, University of Chinese Academy of Sciences, Beijing, 100049, China
    \item Lehrstuhl für Technische Physik, Physikalisches Institut, Julius-Maximilians-Universität Würzburg, Am Hubland, 97074 Würzburg, Germany
    \item Würzburg-Dresden Cluster of Excellence ctd.qmat, Julius-Maximilians-Universität Würzburg, Am Hubland, 97074 Würzburg, Germany
    \item Institute of Photonics and Quantum Electronics (IPQ) and Center for Integrated Quantum Science and Technology (IQST), Karlsruhe Institute of Technology, Engesserstr. 5, 76131 Karlsruhe, Germany
    \item Hefei National Laboratory, Hefei, Anhui 230088, China
    \item Department for Quantum Technology, University of Münster, Heisenbergstraße 11, Münster, 48149, Germany
        \\
	$^\#$These authors contributed equally.\\
    $^\dagger$ Present address: Toshiba Europe, Ltd., 208 Cambridge Science Park, Milton Road, Cambridge, CB4 0GZ, United Kingdom\\
    $^{\dagger\dagger}$ Present address: PicoQuant GmbH, Rudower Chaussee 29, 12489 Berlin, Germany
\\
	\\$^\ast$e-mail: tobias.heindel@uni-muenster.de
\end{affiliations}

\begin{abstract}
Semiconductor quantum dots have matured into a leading platform for deterministic single-photon sources and have recently shown an advantage over attenuated lasers in quantum cryptography. Their use in quantum key distribution (QKD), however, has so far been limited to clock rates of about 200\,MHz under active state encoding, an order of magnitude below laser-based systems. Here we implement polarization-encoded BB84 QKD at gigahertz system clock rates using quantum-dot single-photon sources in two wavelength bands, at 935\,nm and in the telecom C-band at 1557\,nm. Strongly Purcell-enhancing hybrid circular Bragg grating cavities shorten the emission lifetimes to 55\,ps and 68\,ps, respectively, and electro-optic modulators prepare random polarization states at 1.28\,GHz and 2.5\,GHz. We obtain quantum bit error ratios of 6.7\% and 5.6\% with $g^{(2)}(0)$ values of 0.015 and 0.031, respectively. Raw key rates of 269\,kbit\,s$^{-1}$ and 633\,kbit\,s$^{-1}$ yield asymptotic secure key rates of 31.1\,kbit\,s$^{-1}$ and 102.9\,kbit\,s$^{-1}$, and a finite-key analysis confirms 16\,kbit\,s$^{-1}$ and 51.9\,kbit\,s$^{-1}$. The C-band system tolerates 31.9\,dB of channel loss, corresponding to about 160\,km of standard optical fiber. These results establish gigahertz-rate quantum communication with quantum-dot single-photon sources.
\end{abstract}

\section*{Introduction}\label{sec:intro}
In quantum cryptography, fundamental laws of quantum physics are exploited to enhance the security of cryptographic tasks. Quantum key distribution (QKD) is by far the most studied application in this field, enabling the establishment of a secret key between trusted parties. The first QKD protocol, BB84, was proposed by Bennett and Brassard \cite{Bennett1984} and soon adapted to attenuated lasers, i.e.\ weak coherent sources \cite{Bennett1992a}. This gave rise to a rich field of research \cite{Gisin2002,Lo2014,Pirandola2020}, in particular around the decoy-state concept \cite{decoyHwang,decoyHKLo,decoyWang,Gruenenfelder2023}. With the advent of solid-state single-photon sources based on semiconductor quantum dots (QDs) \cite{Michler2000} and color centers in diamond \cite{Brouri2000,Kurtsiefer2000}, single-photon sources also quickly gained interest and were considered early on as potential candidates to push the performance of QKD. Since the first reports on single-photon QKD \cite{Waks2002,Beveratos2002}, various advances have been reported, including implementations at different wavelengths under optical and electrical excitation, using different encoding schemes, in optical fibers or free-space optical links~\cite{Vajner2022}. As both QD device technology and experimental capabilities improved \cite{Senellart2017}, the field of quantum cryptography using single \cite{Heindel2012,Rau2014} and entangled \cite{Dzurnak2015,BassoBasset2021,Schimpf2021} photons from QD sources has seen a revival~\cite{Heindel2023,Holewa2025}. Recent advances in this field include concepts for efficient finite-key distillation \cite{morrison2023single}, benchmarking of single-photon vs. faint-laser QKD \cite{Portella2025}, hybrid single-photon decoy experiments \cite{Bloom2025,BrookeBarnes2026}, reports on QKD in deployed optical fibers \cite{Zahidy2024,Yang2024} as well as single-photon-based experiments reporting an advantage relative to weak coherent pulses in QKD~\cite{Zhang2025} and cryptographic primitives beyond QKD \cite{Vajner2026}. Moreover, quantum emitters in emerging material platforms, such as 2D materials \cite{Gao2023}, hexagonal boron nitride \cite{Samaner2022,AlJuboori2023,Tapsin_2026}, and single organic molecules~\cite{Murtaza2023}, have been employed in QKD experiments. Laboratory experiments~\cite{Li2023} and commercial QKD systems (ID~Quantique, \url{https://www.idquantique.com}; Toshiba, \url{https://www.global.toshiba}) based on weak coherent pulses have established typical clock rates of 1\,GHz and 2.5\,GHz, with record speeds up to 10\,GHz~\cite{Takesue2007}. In contrast, experimental implementations of quantum cryptography using QD devices have been limited to clock rates in the range of $\approx$100\,MHz, with the highest clock rate under active state encoding reaching 200\,MHz \cite{Heindel2012}. Since the secure key rate scales linearly with the clock rate, this order-of-magnitude gap directly limits the practical key rates of single-photon QKD, even where single photons already offer an advantage per pulse~\cite{Zhang2025}. Notable efforts have recently been undertaken to approach the regime of GHz clock speeds in proof-of-principle experiments towards single-photon QKD \cite{Yang2024}. The required ultra-short lifetimes and high-bandwidth state encoding, however, have so far prevented QKD at GHz clock rates. 
In this work, we report implementations of BB84 QKD at gigahertz system clock speeds using engineered single-photon sources emitting in two different wavelength bands. The sources are each based on a single semiconductor QD embedded in a hybrid circular Bragg grating microcavity, resulting in a pronounced Purcell enhancement reducing the emission lifetime to well below 100\,ps in both experimental realizations. By combining such fast single-photon emission with high-bandwidth, random polarization-state encoding via electro-optic modulators (EOMs) in single-pass configuration, we achieve quantum bit error ratios of $\approx 6\%$ at system clock rates in the GHz range. For the implementation at near-infrared wavelengths (935\,nm, $g^{(2)}(0)=0.015$), we observe a raw key rate of 269\,kbit\,s$^{-1}$ at a clock rate of 1.28\,GHz. For the second implementation at telecom C-band wavelengths (1557\,nm, $g^{(2)}(0)=0.031$), a raw key rate of 633\,kbit\,s$^{-1}$ is achieved at an almost doubled clock rate of 2.5\,GHz. Furthermore, we carry out a detailed security analysis and compare our results with previous single-photon QKD experiments. Our results demonstrate that single-photon sources can be employed in QKD systems operating in the GHz regime.

\section*{Main}

\textbf{Experimental setup}\label{sec:setup}\\*
\begin{figure}[htbp]
    \centering
    \includegraphics[width=1.\textwidth]{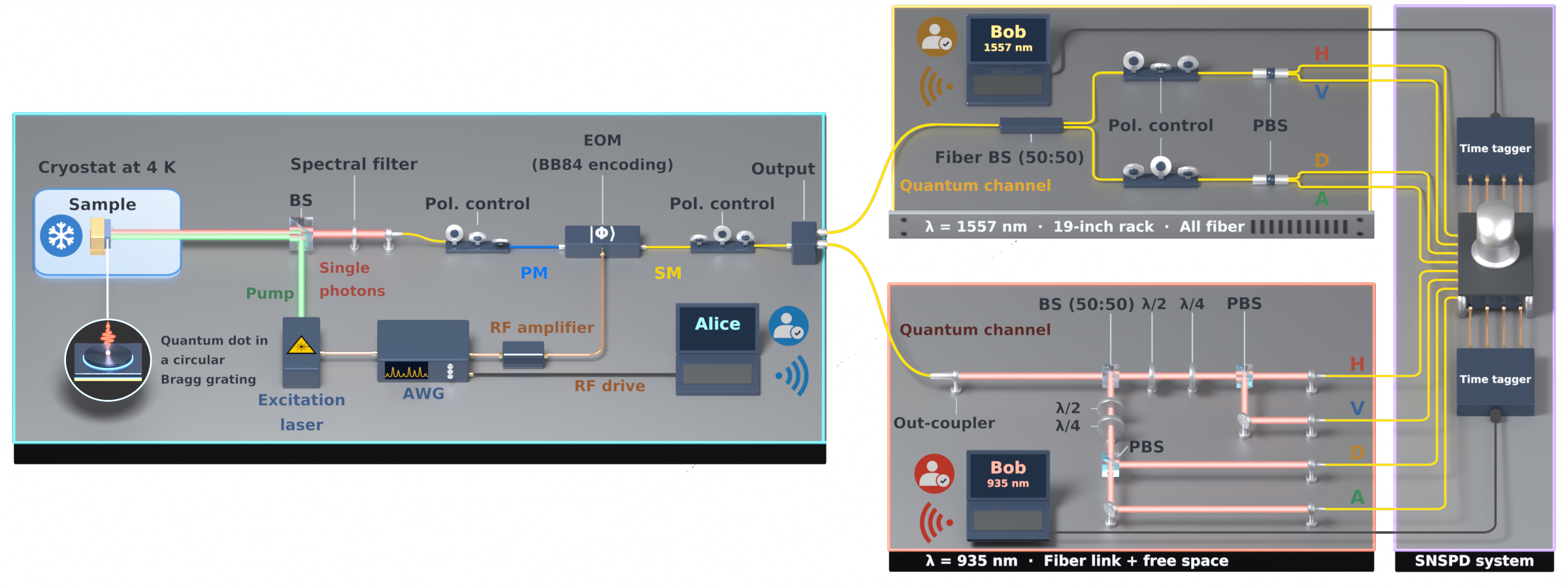}
    \caption{\textbf{Experimental setup for dual-band single-photon QKD.} Alice generates single photons at 935\,nm (1.28\,GHz clock rate) or 1557\,nm (2.5\,GHz clock rate) using a QD microcavity single-photon source (SPS) and randomly encodes the four BB84 states onto the polarization of individual photons using a fiber-coupled electro-optic modulator (EOM), which is controlled by an arbitrary waveform generator (AWG) and an amplifier. The polarization-encoded qubits propagate through a quantum channel to be received by one of the Bob modules. Here they are detected in a 4-state polarization analyzer with passive basis choice, assembled from bulk optics (935\,nm) or fiber components (1557\,nm). (BS: beam splitter, LP: linear polarizer, PBS: polarizing beam splitter, Amp: RF amplifier, SM: single-mode, PM: polarization-maintaining).}
	\label{fig:Setup}
\end{figure}
The experimental setup used to implement the BB84 QKD protocol in this work is illustrated in Fig.~\ref{fig:Setup}. On Alice's side, the respective single-photon source is operated in a cryogenic (4\,K) confocal microscopy setup, comprising a closed-cycle cryostat and a low-temperature microscope objective for photon collection (NA$_\textrm{935\,nm}=0.8$ and NA$_\textrm{1557\,nm}=0.7$). Optical excitation of the QD devices at 1.28\,GHz and 2.5\,GHz, respectively, is achieved using pulsed, spectrally shaped lasers (cf. Methods for details). Single-photon pulses emitted by the QD devices are spectrally filtered and set to a defined polarization. Next, polarization encoding of the four BB84 states is performed using a customized electro-optic phase modulator (EOM) in single-pass configuration. The EOM is driven by a 12-bit arbitrary waveform generator (AWG) followed by an amplifier stage, together providing a 4-level voltage waveform that follows a random sequence for protocol execution. The random 12-bit sequences are derived from a pre-stored set of quantum random numbers generated by measuring vacuum fluctuations and provided by the Australian National University (\url{https://qrng.anu.edu.au}). As is common in proof-of-principle QKD demonstrations, the random sequence is pre-stored in the AWG memory and replayed periodically; the implications for security are discussed in the Methods. The fiber polarization controller following the EOM is used to map the EOM's output states onto Bob's BB84 bases. On the receiver side, two different Bob modules are used for the QKD experiments in different wavelength bands, both of which, however, follow the same concept of a passive basis-choice 4-state polarization analyzer. A 50:50 beam splitter (BS) passively realizes the random basis choice, followed by two polarizing beam splitters (PBS). Two sets of half- and quarter-wave plates are used to rotate the photon polarization states into the four protocol states and simultaneously correct for finite ellipticities. This concept is realized using bulk optics in the case of the Bob module designed for 935\,nm, while the C-band Bob module is assembled from fiber components. After polarization decoding, flying qubits are detected using a 4-channel superconducting nanowire single-photon detector (SNSPD) system featuring a quantum efficiency of 85\% and 88\% at 935\,nm and 1557\,nm, respectively. Arrival times of single photons in each detection channel (instrument response function: 30\,ps (FWHM)) are recorded using time-tagging electronics. Synchronization of Alice and Bob is carried out using short electrical pulses (SYNC) transmitted via a coaxial cable between the AWG and the time tagger. For further details on the experimental setup, see the Methods section. \\
\newline
\textbf{GHz-clocked quantum-dot single-photon sources}\\*
\begin{figure}[htbp]
    \centering
    \includegraphics[width=1.\textwidth]{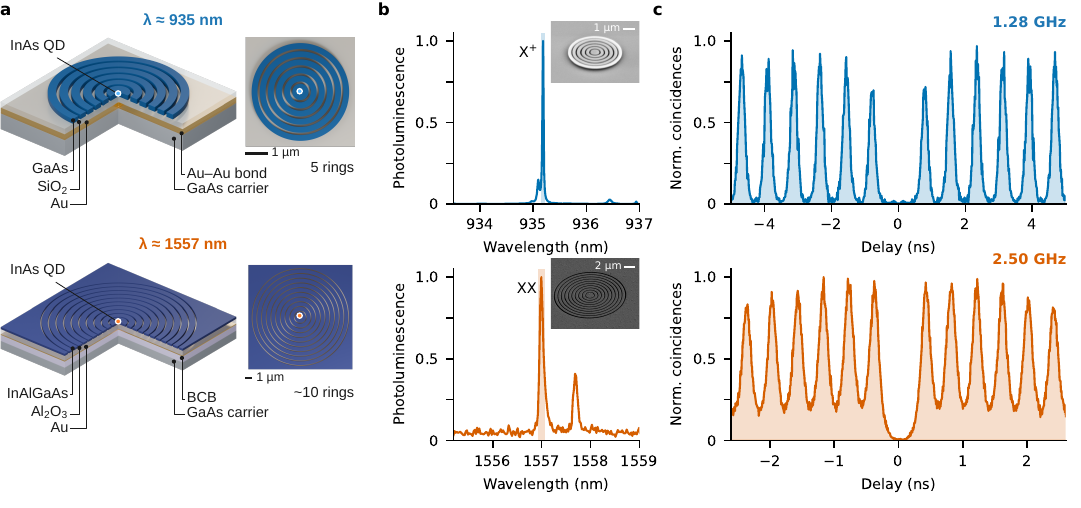}
    \caption{\textbf{GHz operation of single-photon sources emitting at 935\,nm (upper panel) and 1557\,nm (lower panel). a}, Schematics of the hybrid circular Bragg grating designs used for the single-photon sources in this work; drawn to scale. \textbf{b}, Emission spectra. Inset: Scanning electron microscopy images of representative fabricated devices. Shaded areas indicate the spectral filter bandwidths (0.08\,nm and 0.14\,nm, respectively). \textbf{c}, Second-order autocorrelation measurements for the emission spectra in (\textbf{b}) at 1.28\,GHz and 2.5\,GHz optical clock rate, respectively. Antibunching values of $g^{(2)}_\textrm{935\,nm}(0) = 0.015(1)$ and $g^{(2)}_\textrm{1557\,nm}(0) = 0.031(7)$ are extracted.}
	\label{fig:Devices}
\end{figure}
The two single-photon sources used in this work share the same device concept: a single InAs QD embedded in a thin semiconductor membrane that is patterned into a hybrid circular Bragg grating (hCBG) cavity on a low-index spacer and a gold back-reflector. This architecture combines Purcell enhancement with directional, near-Gaussian emission for efficient photon collection. In both cases, the cavity geometry and layer stack illustrated in Fig.~\ref{fig:Devices}a are optimized for the respective target wavelength. The 935\,nm source relies on well-established InAs/GaAs QDs in a GaAs membrane, into which the microcavity is deterministically patterned \cite{Rickert2025a}. Shifting the emission into the telecom C-band at 1557\,nm requires a different material and strain situation for QD growth: here the QDs are embedded in an InAlGaAs membrane with reduced lattice mismatch, which yields larger QD sizes with correspondingly red-shifted emission, while the grating dimensions are scaled up accordingly \cite{kim_two-photon_2025,kaupp_purcellenhanced_2023}. Details on design, fabrication and characterization are given in the respective references.

The SPS emitting in the near-infrared is excited quasi-resonantly (p-shell at 907.9\,nm) using picosecond laser pulses at a repetition rate of 1.28\,GHz obtained via repetition-rate multiplication from an 80\,MHz laser system (see Methods for details). The resulting spectrum is shown in Fig.~\ref{fig:Devices}b (top). For the QKD experiments, the photons emitted by the positively charged exciton ($\mathrm{X^+}$) at $\lambda = 935$\,nm are filtered using a monochromator. The strongly Purcell-enhanced QD transition features an ultra-short decay time of $T_1^{\mathrm{X}^+} = 55(3)$\,ps. The corresponding second-order autocorrelation measurement depicted in Fig.~\ref{fig:Devices}c (top) confirms single-photon emission with an extracted raw antibunching value of $g^{(2)}_\textrm{935\,nm}(0) = 1.5(1)\%$.

\begin{figure}[htbp]
    \centering
    \includegraphics[width=1\textwidth,height=1\textheight,keepaspectratio]{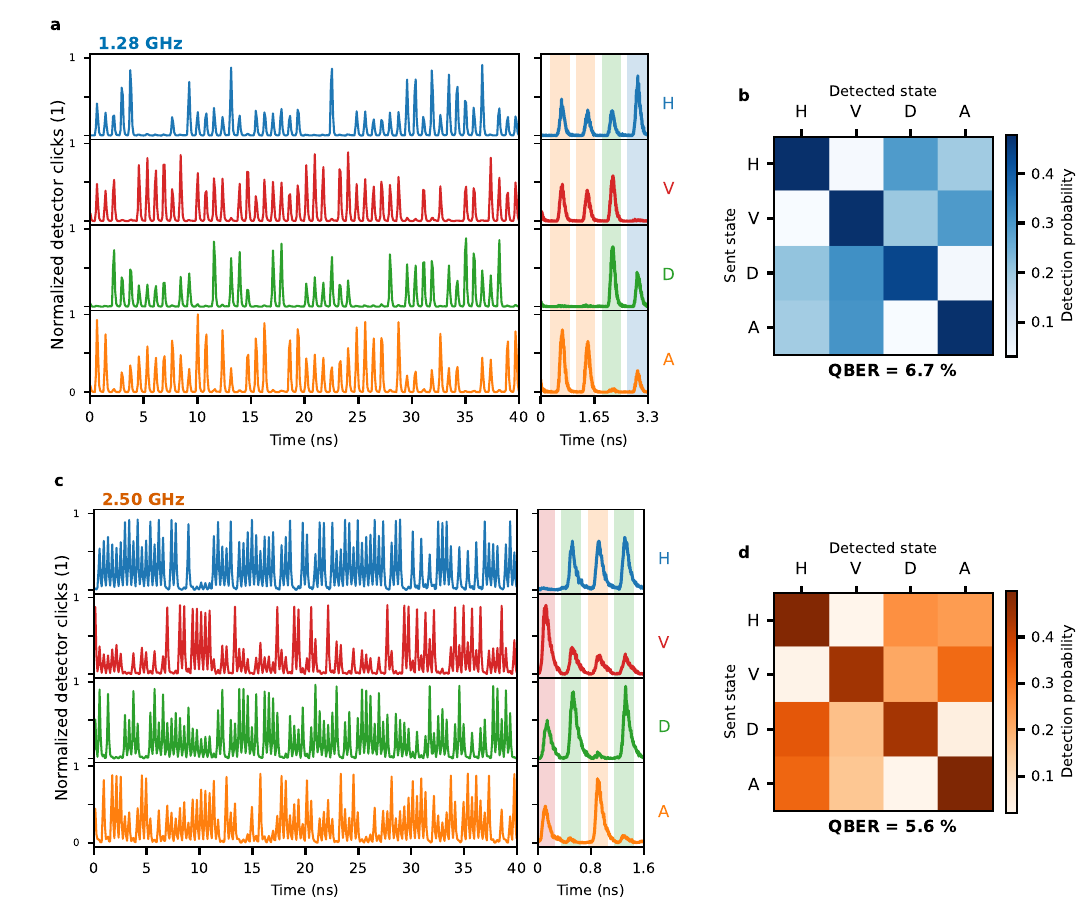}
    \caption{\textbf{BB84-state encoding with single photons at GHz clock rates.} \textbf{a}, Sample data for photon arrival time traces recorded in the four receiver channels during QKD experiments at a system clock rate of 1.28\,GHz using the 935\,nm single-photon source. \textbf{b}, Corresponding input-output matrix visualizing the BB84-state analysis. \textbf{c},\textbf{d}, Same measurements for the telecom single-photon source operating at 1557\,nm and a system clock rate of 2.5\,GHz. The row-normalized input-output matrices show the conditional detection probabilities for the four BB84 polarization states.}
    \label{fig:timetraces}
\end{figure}

The SPS emitting in the telecom C-band is driven by two-photon excitation (TPE) of the biexciton (XX) using femtosecond laser pulses at a repetition rate of 2.5\,GHz, which are spectrally shaped by a pulse slicer (see Methods for details). The resulting QD device spectrum is shown in Fig.~\ref{fig:Devices}b (bottom), featuring emission lines from the neutral exciton state (X) at 1550.4\,nm, the biexciton state (XX) at 1557.0\,nm, and a charged biexciton state ($\mathrm{XX^*}$) at 1557.7\,nm. For the QKD experiments, the XX photons are filtered using three volume-Bragg-grating notch filters followed by a spectrometer. The XX transition exhibits a decay time of $T_1^{\mathrm{XX}} = 68(1)$\,ps, which enables operation at this high clock rate. The corresponding autocorrelation measurement in Fig.~\ref{fig:Devices}c (bottom) confirms strongly suppressed multiphoton emission with $g^{(2)}_\textrm{1557\,nm}(0) = 0.031(7)$, mainly limited by residual pulse overlap due to the finite XX lifetime.\\
\newline
\textbf{QKD results at 935\,nm}\label{sec:results_935}\\*
Using the setup presented in Fig.~\ref{fig:Setup}, we first perform QKD experiments at a system clock rate of 1.28\,GHz using the 935\,nm single-photon source. The polarization-state encoding at gigahertz clock rate is visualized in Fig.~\ref{fig:timetraces}a showing the photon arrival-time statistics recorded by Bob's detection system within a 40\,ns time window. The panels on the right show zoomed-in views of the first four pulses of the time traces, with the shaded regions indicating the intended polarization state in each time bin. From the time traces we infer the input-output matrix shown in Fig.~\ref{fig:timetraces}b. The observed diagonal structure verifies the successful encoding of BB84 states in single photons at gigahertz clock rates.

\begin{figure}[htbp]
        \centering          \includegraphics[width=1\textwidth]{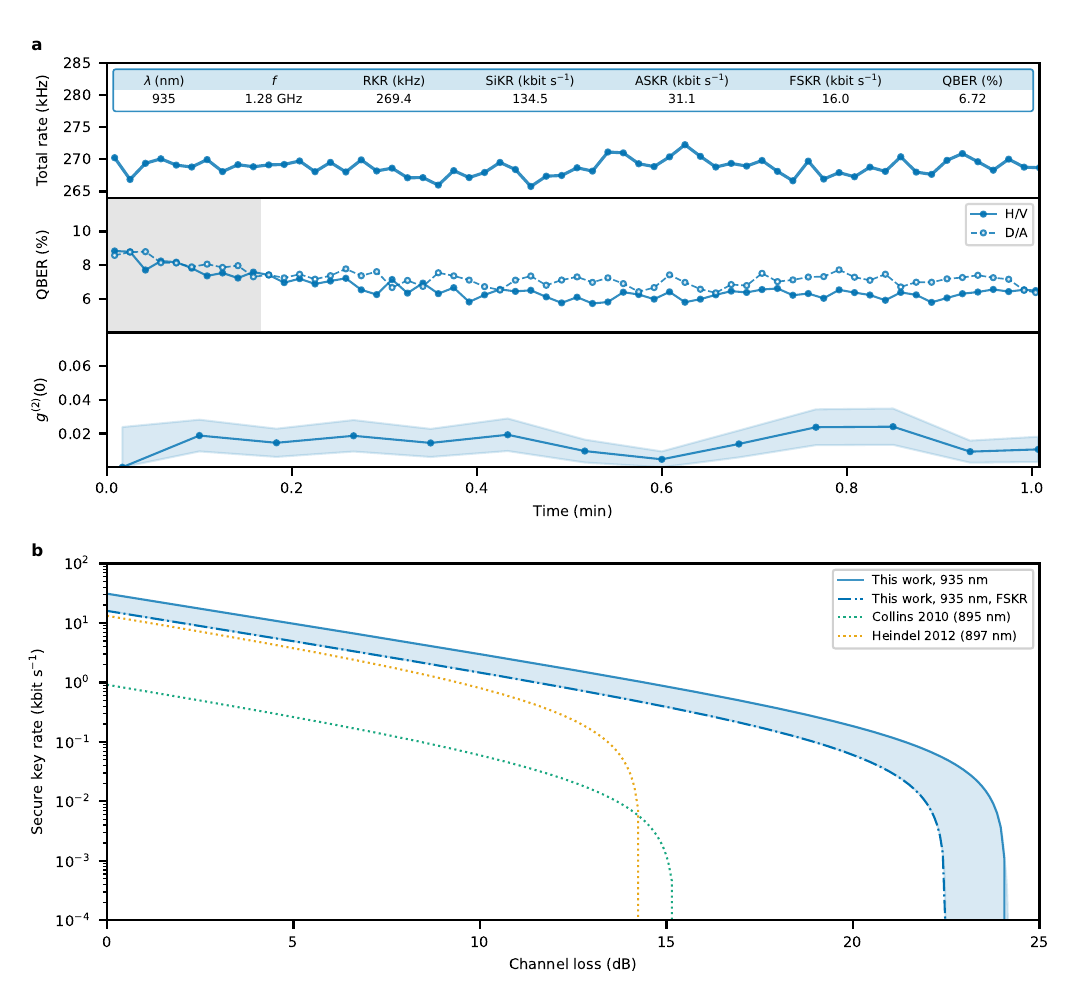}
    \caption{\textbf{Real-time monitoring in single-photon QKD at 935\,nm and 1.28\,GHz clock rate.} \textbf{a}, Raw key rate (top), QBER (middle), and $g^{(2)}(0)$ (bottom) during a 61\,s long sequence (averages: 269.4\,kHz, 6.7\%, and 1.5(1)\%, respectively). Inset in top panel: table summarizing the distilled key rates (RKR: raw key rate, SiKR: sifted key rate, ASKR: asymptotic secure key rate, FSKR: finite-key secure key rate). \textbf{b}, Secure key rate versus channel loss for the QKD setup (solid: asymptotic, dash-dotted: FSKR) compared with selected previous experimental implementations of the 4-state BB84 protocol.}
	\label{fig:Fig_4}
\end{figure}

To evaluate the performance of the 935\,nm QKD system, we analyzed the key figures of merit in several measurement runs. Fig.~\ref{fig:Fig_4} shows the extracted experimental parameters, i.e.\ raw key rate, QBER, and $g^{(2)}(0)$, during a representative measurement run. We observe a mean raw key rate of (269.4$\pm$1.3)\,kHz across the four channels, resulting in approximately 16\,Mbit of raw key material within a recording duration of 61\,s. The QBER is elevated during the first seconds while the modulator settles thermally (shaded region in Fig.~\ref{fig:Fig_4}a; see Methods); these data are conservatively included in the analysis, as they do not significantly affect the average QBER. After sifting, we obtain an overall average QBER of (6.7$\pm$0.6)\%, with basis-specific mean values of $Q^{\textrm{Z}} = 6.4$\% and $Q^{\textrm{X}} = 7.1$\%. The QBER can be attributed mainly to imperfections in the polarization-state preparation: in addition to the finite extinction ratio of the EOM, temporal broadening introduced by the repetition-rate multiplication scheme can increase the probability of errors in the state preparation.

Within the security analysis we first determine the asymptotic key rate of our QKD system via the GLLP method \cite{gottesman2002security} and then perform a finite-key analysis according to ref.~\cite{morrison2023single}. The results are summarized in the table in Fig.~\ref{fig:Fig_4}a.
The simulated asymptotic secure key rate (SKR) as a function of channel loss for the 935\,nm setup is shown by the solid blue curve in Fig.~\ref{fig:Fig_4}b. Parameters used for the calculation of the SKR are listed in the Methods, Extended Data Table~\ref{tab:simulation_parameters_all}. The system achieves an SKR of 31.1\,kbit\,s$^{-1}$ at 0\,dB channel loss and tolerates a maximum loss of 24.1\,dB. 
Even in the finite-key regime (dash-dotted blue line), evaluated for a block size of 16\,Mbit, the system maintains a similar trend at low losses and sustains positive key generation up to 22.4\,dB, outperforming previous work on 4-state BB84 QKD in this wavelength regime \cite{Collins2010,Heindel2012}. Recent low-loss hollow-core fibers optimized for the near-infrared (0.65\,dB/km) would translate this loss budget into about 35\,km of fiber, compared with about 13\,km for standard 780HP fiber, and into up to about 190\,km if the projected losses of 0.12\,dB/km are reached~\cite{carosini2026quantum}. Note that single-photon QKD in the 900\,nm spectral range was recently also reported using a modified 3-state QKD protocol \cite{Zhang2025} (cf. Table~\ref{tab:literature comparison}), which together with higher end-to-end efficiency enabled the authors to overcome the weak coherent-state rate limit.\\
\newline
\textbf{QKD results at 1557\,nm}\label{sec:results_1550}\\*
\begin{figure}[htbp]
        \centering          \includegraphics[width=1\textwidth]{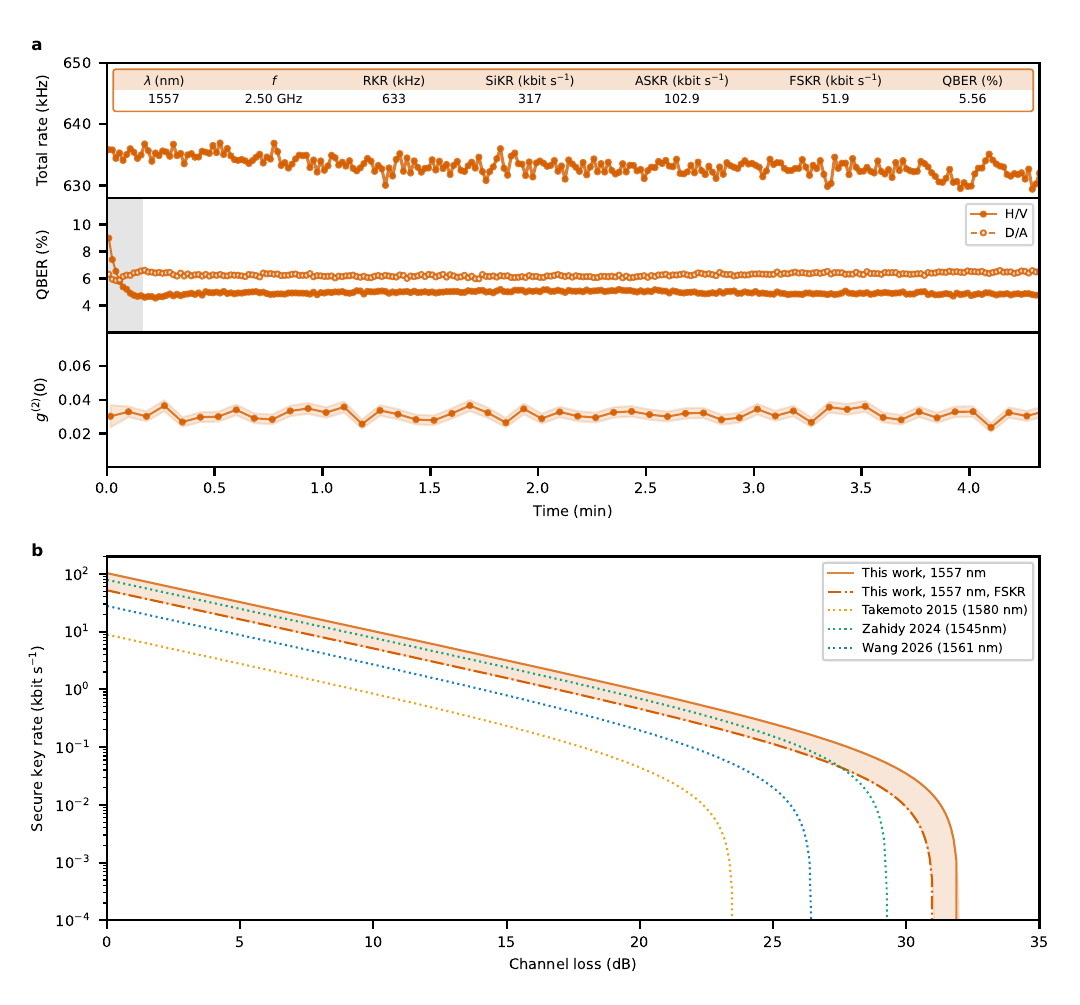}
    \caption{\textbf{Real-time monitoring in single-photon QKD at 1557\,nm and 2.5\,GHz clock rate.} \textbf{a}, Raw key rate (top), QBER (middle), and $g^{(2)}(0)$ (bottom) during a 260\,s long sequence (averages: 633\,kHz, 5.6\%, and 3.1\%, respectively). Inset in top panel: table summarizing the distilled key rates. \textbf{b}, Secure key rate versus channel loss for the QKD setup (solid: asymptotic, dash-dotted: FSKR) compared with previous works.}
	\label{fig:Fig_5}
\end{figure}
Figure~\ref{fig:timetraces}c,d shows the corresponding photon arrival-time traces and input-output matrix for the telecom C-band SPS at 2.5\,GHz. The short radiative lifetime of the Purcell-enhanced SPS facilitates operation at such high clock rates while limiting the temporal overlap between consecutive photon wave packets. Despite the significantly higher clock rate, the pronounced diagonal structure of the input-output matrix confirms the successful polarization-state encoding at multi-gigahertz clock speeds. Deviations from the ideal case, visible in both matrices, result from finite detection efficiency mismatches across the detection channels and imperfect polarization state preparation. 

Next, we assess the performance of the 1557\,nm QKD system in terms of its key figures of merit, again during multiple measurement runs. The time-resolved total count rate, QBER and $g^{(2)}(0)$ are shown in Fig.~\ref{fig:Fig_5}a. The mean detection rate is (633.3$\pm$1.4)\,kHz summed over all four channels, resulting in approximately 165\,Mbit of total detections within the recording of 260\,s, and stable system operation is observed over the entire measurement period. Following the same basis assignment and sifting procedure, we obtain an overall average QBER of (5.6$\pm$0.2)\%, with mean values of $Q^{\textrm{Z}} = 4.9$\% for the H/V basis and $Q^{\textrm{X}} = 6.2$\% for the D/A basis. Given the low detector dark-count rate and the high extinction ratio of the receiver module, the residual QBER is primarily attributed to imperfect state preparation. A significant contribution to the QBER likely stems from the finite rise and fall times of the AWG output (81\,ps), which occupy a non-negligible fraction of the 400\,ps clock period and can degrade the polarization-state preparation. Timing jitter of the excitation laser may also contribute to the QBER, given the finite settling time of the AWG output. We therefore attribute the higher QBER compared with previous QD-based QKD demonstrations mainly to the GHz clock rate rather than to an intrinsic limitation of the single-photon sources.  

Using the simulation parameters summarized in Extended Data Table~\ref{tab:simulation_parameters_all}, the resulting secure key rate for the 1557\,nm setup is shown in Fig.~\ref{fig:Fig_5}b. Additional system performance metrics can be found in the table in Fig.~\ref{fig:Fig_5}a. In the asymptotic case (solid orange curve), the system achieves 102.9\,kbit\,s$^{-1}$ at 0\,dB channel loss and tolerates up to 31.9\,dB of loss, corresponding to a transmission distance of up to 160\,km in standard telecom fiber (0.2\,dB/km at 1557\,nm). As in the 935\,nm setup, the finite-key analysis (dash-dotted curve), evaluated for a block size of 165\,Mbit, yields a secure key rate of 51.9\,kbit\,s$^{-1}$ at 0\,dB and sustains positive key generation up to 31\,dB. The finite-key curve follows the asymptotic trend at low loss before decreasing more rapidly with increasing loss due to larger statistical uncertainties arising from the finite block size.

As shown in Fig.~\ref{fig:Fig_5}b, our C-band implementation outperforms previous telecom QD-SPS demonstrations of BB84 and its 3-state variant with active state encoding across all loss regimes, including the 4-state implementations of Takemoto \textit{et al.}~\cite{Takemoto2015} (up to 120\,km) and Zahidy \textit{et al.}~\cite{Zahidy2024} (13.2\,kbit\,s$^{-1}$ at 9.6\,dB), as well as the 3-state time-bin implementation of Wang \textit{et al.}~\cite{Wang2026} (2.3\,kbit\,s$^{-1}$ over 40\,km at 75.9\,MHz).\\
\newline
\textbf{Comparative benchmarking of QKD results}\label{sec:comparison}\\*
The key figures of merit of both implementations are summarized in the insets of Fig.~\ref{fig:Fig_4}a and Fig.~\ref{fig:Fig_5}a; the parameters used in the key rate calculations are listed in Extended Data Table~\ref{tab:simulation_parameters_all} (Methods). Table~\ref{tab:literature comparison} places our results in the context of representative SPS-based QKD demonstrations across both wavelength regimes~\cite{Collins2010,Heindel2012,Takemoto2015,Zahidy2024}. Results based on 3-state protocols~\cite{Zhang2025,Wang2026} are listed for completeness; as these rely on different security assumptions and post-processing, their key rates are not directly comparable to 4-state BB84. Our clock rates exceed those of the listed implementations by a factor $>$6 at short wavelengths and $>$10 in the telecom C-band regime. In both regimes, our key rates likewise surpass those reported in the listed previous 4-state BB84 implementations. These rates are achieved even though the QBER is higher than in the previous demonstrations and the system efficiency is not yet optimized, leaving room for improvement in both respects.

These results indicate that increasing the operating clock speed of SPS-based QKD systems into the GHz regime can substantially increase the achievable secret key rate. However, the clock rate alone does not determine the overall system performance. The combined influence of source brightness, system efficiency, QBER and multiphoton emission probability determines the resulting secure key rate. 
Comparing the two implementations highlights different system behaviors and trade-offs. At 935\,nm, although the mean QBER of 6.7\% is well below the theoretical threshold of 11\%, the security penalties associated with error correction and privacy amplification significantly reduce the resulting secure key rate. By contrast, the telecom C-band system at 1557\,nm operates at a clock rate of 2.5\,GHz, which is, to the best of our knowledge, the highest clock rate reported for an SPS-based QKD system, and achieves an SKR of 102.9\,kbit\,s$^{-1}$ alongside a lower mean QBER of 5.6\%.\\
\begin{table}
    \centering
    \resizebox{\textwidth}{!}{%
    \begin{tabular}{c|c|c|c|c|c|c|c|c}
          & Wavelength & Clock rate & Encoding & QBER (\%) & RKR &  SiKR & ASKR & FSKR\\
        \hline \hline
        This work & 935\,nm & 1.28\,GHz & pol./4-state & 6.72 & 269.4\,kbit\,s$^{-1}$ & 134.5\,kbit\,s$^{-1}$ & 31.1\,kbit\,s$^{-1}$ & 16\,kbit\,s$^{-1}$\\ 
        Collins et al. \cite{Collins2010} & 895\,nm & 40\,MHz & pol./4-state & 1.22 & - & - & 0.91\,kbit\,s$^{-1}$ &-\\ 
        Heindel et al. \cite{Heindel2012} & 897\,nm & 182.6\,MHz & pol./4-state & 3.64 &- & 27.2\,kbit\,s$^{-1}$ &- & -\\
        Heindel et al. \cite{Heindel2012} & 650\,nm & 200\,MHz & pol./4-state & 4.1 &- & 95.0\,kbit\,s$^{-1}$ &- & -\\
        Zhang et al. \cite{Zhang2025} & 884\,nm & 76.1\,MHz & pol./3-state & 2.54 &- &- &- & 4.3\,Mbit\,s$^{-1}$ (0.17\,dB)\\
        This work & 1557\,nm & 2.50\,GHz & pol./4-state & 5.56 & 633.3\,kbit\,s$^{-1}$ & 317\,kbit\,s$^{-1}$ & 102.9\,kbit\,s$^{-1}$ & 51.9\,kbit\,s$^{-1}$\\ 
        Takemoto et al. \cite{Takemoto2015} & 1580\,nm & 62.5\,MHz & time/4-state & 2.30 & 9\,kbit\,s$^{-1}$ (estimated) & 79.9\,bit\,s$^{-1}$ (19.4\,dB) & 27.6\,bit\,s$^{-1}$ (19.4\,dB) &-\\
        Zahidy et al. \cite{Zahidy2024} & 1545\,nm & 72.6\,MHz & pol./4-state & 3.83 & 47.9\,kbit\,s$^{-1}$ &- & 13.2\,kbit\,s$^{-1}$ (9.6\,dB) & 2\,kbit\,s$^{-1}$ (9.6\,dB)\\
        Wang et al. \cite{Wang2026} & 1561\,nm & 75.9\,MHz & time/3-state & 0.98 & 16.9\,kbit\,s$^{-1}$ &- &- & 12.1\,kbit\,s$^{-1}$ (0\,km) \\
    \end{tabular}%
    }
    \caption{\textbf{Comparison of selected QKD experiments using QD single-photon sources.}}
    \label{tab:literature comparison}
\end{table}
\newline
\textbf{Conclusion and outlook}
\label{sec3_discussion}\\*
In this work, we demonstrated GHz-clocked BB84 QKD using QD single-photon sources in two distinct wavelength regimes with active polarization modulation. The C-band and near-infrared systems operate at clock rates of 2.5\,GHz and 1.28\,GHz, respectively. These results establish QD single-photon sources as a viable platform for complete prepare-and-measure QKD protocols, including active state preparation, at GHz clock rates.

Both implementations leave room for improvement: their secure key rates can be increased further by improving the overall system efficiency. At 935\,nm, repetition-rate multiplication of the excitation laser reduces the available pulse energy, which limited the achievable count rate (see Methods section). In the C-band system, blinking observed in the autocorrelation measurements of the QD-SPS reduces the effective photon-generation efficiency, while the radiative dynamics of the biexciton-excitation cascade impose a characteristic timescale for the QD to return to the ground state and become available for the subsequent excitation cycle \cite{Behrends2026b}. Increasing the photon extraction efficiency \cite{tomm_bright_2021,zhai_low-noise_2020,Zhang2025} and employing further photonic engineering to reduce the exciton lifetime alongside that of the biexciton could therefore increase the photon generation rate and improve the overall QKD performance. 

The significance of this work lies in the GHz clock rate achieved in a QD-based QKD implementation rather than in the key rate itself, which laser-based GHz QKD systems still exceed with 64 and 116\,Mbit\,s$^{-1}$ over 10\,km of fiber~\cite{Gruenenfelder2023,Li2023}. Combined with the brightness and end-to-end efficiencies demonstrated for QD sources~\cite{tomm_bright_2021,Zhang2025}, GHz operation is the missing ingredient for single-photon QKD to surpass the weak-coherent-pulse limit at practical rates. Beyond QKD, GHz-clocked deterministic sources benefit other cryptographic primitives that gain from single photons~\cite{Vajner2026}, as well as quantum networks, where repeater architectures rely on fast and efficient photon sources to overcome transmission losses~\cite{Azuma2023}. Photonic quantum computing is likely to profit most. In measurement- and fusion-based architectures, the logical clock rate is ultimately set by the rate at which resource photons are generated and processed~\cite{Bartolucci2023,PsiQuantum2025}, and the rate of $N$-photon events scales with the $N$-th power of the single-photon rate~\cite{Wang2019}. Quantum-dot sources already supply the photons for first single-photon-based quantum computing platforms~\cite{Maring2024} and can directly generate entangled photonic cluster states~\cite{Cogan2023,Coste2023}. Combined with active temporal-to-spatial demultiplexing and with the generation of highly indistinguishable photons at GHz repetition rates demonstrated with the same device concept~\cite{Rickert2025a,Behrends2026b}, the Purcell-enhanced sources and GHz-rate control electronics used here open a route towards substantially faster photonic quantum processors.

\clearpage

\section*{Methods}\label{sec:methods}
\textbf{GHz operation of single-photon sources}\\*
To enable system clock rates in the GHz regime in both QKD implementations, we used spectrally shaped laser pulses at high repetition rates. For the 935\,nm single-photon source, we achieved a clock rate of 1.28\,GHz by repetition-rate multiplication of a picosecond laser based on an optical parametric oscillator with a native repetition rate of 80\,MHz. Sequential rate-doubling up to the factor $\times$16 is achieved using a self-built folded cascade of beam splitters and delay stages, resulting in an excitation pulse separation of 781\,ps (see ref.~\cite{Rickert2025a} for a schematic drawing).
Due to the splitting of the initial laser input power, the average excitation power at the sample is limited to $\approx 33\,\mu$W at 1.28\,GHz, corresponding to a pulse energy of $\approx 26$\,fJ, well below the saturation pulse energy of $\approx 88$\,fJ ($\approx 7\,\mu$W at 80\,MHz) of the QD under these conditions. Quasi-resonant excitation of the QD device is achieved by picosecond laser pulses at 907.9\,nm with a bandwidth of 0.3\,nm. \\
For the 1557\,nm single-photon source, we use a pulsed telecom laser with a native repetition rate of 2.5\,GHz ($\approx 1560\,$nm center emission wavelength, $<$250\,fs pulse width). Two-photon resonant excitation is implemented using a pulse slicer to shape pulses with half of the transition energy between the XX state and the ground state (see ref.~\cite{Behrends2026b} for details on two-photon resonant excitation).
To estimate the suppression of multi-photon emission events, second-order autocorrelation histograms were obtained from the time-tags recorded on the receiver side. The antibunching values stated in this work are extracted via $g^{(2)}(0) = A_0/{A}_{n\neq0}$, where $A_0$ is the area of the central peak and $A_{n\neq0}$ the mean area of the side peaks. All peak areas were obtained by integrating the raw coincidences within a full repetition period around each peak.\\
\newline
\textbf{High-bandwidth polarization-state encoding and synchronization}\\*
The active polarization-state encoding at GHz clock rates is implemented using an arbitrary waveform generator (AWG) in combination with customized fiber-coupled electro-optic phase modulators (EOMs) in single-pass configuration (EOSPACE Inc.\ for 935\,nm and Exail for 1557\,nm). The AWG (Keysight Technologies, model M8190A) operates in 12-bit speed mode (12\,GSa/s) and uses the common clock (excitation clock) as its sample clock, ensuring synchronization with the excitation laser. For both sources, the AWG drives the EOM with a four-level waveform that plays back a sequence of 1024 (935\,nm) or 10{,}000 (1557\,nm) random 12-bit values stored in its memory; the repeated playback ensures sufficient repetitions of each sequence entry for statistical analysis. The samples are stored sequentially as 16-bit numbers: the first 12 bits determine the output voltage level, the subsequent two bits are used in 14-bit precision mode, and the last two bits are reserved for sample marking. The sample marker of the first sample in the sequence is set to a nonzero value, so that at the beginning of each sequence repetition the AWG emits a short electrical pulse (SYNC pulse) at its marker output. The SYNC pulse is recorded by the time tagger together with the detection events and serves as the reference for the temporal alignment between the encoded states and the measurement data. Before each measurement, a 4-level staircase voltage waveform is applied to the EOM during a preparation phase, which allows the state preparation to be adjusted and thermal equilibrium to be established. When the waveform is switched from the staircase to the random sequence, the brief interruption of the RF drive disturbs the thermal equilibrium of the modulator and its driver electronics, which take a few seconds to stabilize again.\\
\newline
\textbf{Key sifting and secure key rate analysis}\\*
For data processing, each detection event is assigned an index $i$ ranging from $0$ to $N-1$, where $N$ is the sequence length, according to $i=\lfloor\Delta t/T\rfloor$. Here, $\Delta t$ is the time difference between the detection event and the nearest preceding SYNC pulse, and $T$ is the clock period. Key sifting is performed by comparing the basis assigned to the detection channel with the basis of the $i$th entry of the random sequence. In our protocol, the H/V (Z) basis is used for key generation and the D/A (X) basis for parameter estimation. During sifting, incorrect detections, such as a V-polarized photon registered in the H channel, are counted to determine the quantum bit error ratio (QBER), defined as the ratio of incorrect to total detections per basis.

The performance is assessed both by an asymptotic key rate analysis using the GLLP method \cite{gottesman2002security} and by a finite-key analysis following ref.~\cite{morrison2023single}. The key rate versus channel loss is simulated from the measured back-to-back parameters (Extended Data Table~\ref{tab:simulation_parameters_all}), assuming a loss-independent intrinsic error rate and the detector dark counts listed, as is standard practice~\cite{gottesman2002security}. For the finite-key analysis, we employ multiplicative Chernoff bounds \cite{Zhang2017} to derive lower bounds on the number of received non-multiphoton events ($\underline{N}_{\textrm{R,nmp}}^{\textrm{X,Z}}$) and random sampling without replacement to obtain an upper bound on the phase-error rate ($\overline{\Phi}^{\textrm{Z}}$). The secure key length $l$ is given by
\begin{equation}
    l=\Bigg\lfloor\underline{N}_{\textrm{R,nmp}}^{\textrm{Z}}\left[1-H(\overline{\Phi}^{\textrm{Z}})\right]-\lambda_{\textrm{EC}}-2\log_2\frac{1}{2\epsilon_{\textrm{PA}}}-\log_2\frac{2}{\epsilon_{\textrm{cor}}}\Bigg\rfloor,
    \label{eq:finite key}
\end{equation}
where the first term represents the privacy-amplified secure contribution, with $H(x) = -x\log_2 x-(1-x)\log_2(1-x)$ denoting the binary Shannon entropy, $\lambda_{\textrm{EC}}$ denotes the information leaked during error correction which is given by $\lambda_{\textrm{EC}}=f_{\textrm{EC}}N_{\textrm{R}}^{\textrm{Z}}H(Q^{\textrm{Z}})$ \cite{morrison2023single}, and the last two terms are the finite-key penalties associated with privacy amplification and correctness, respectively. The lower bound on the number of non-multiphoton events in each basis is given by
\begin{equation}
\underline{N}_{\textrm{R,nmp}}^{b}
=N_{\textrm{R}}^{b}-\overline{N}_{\textrm{mp}}^{b},
\qquad b\in\{\textrm{X},\textrm{Z}\},
\label{eq:non_multiphoton}
\end{equation}
where $N_{\textrm{R}}^{b}$ is the number of sifted detection events in basis $b$ and $\overline{N}_{\textrm{mp}}^{b}$ is the upper bound
on the number of multiphoton emissions associated with that basis.
The expected number of multiphoton emissions is bounded by
\begin{equation}
\langle N_{\textrm{mp}}^{b}\rangle
\leq N_{\textrm{S}}p_b^2
\frac{g^{(2)}(0)\mu^2}{2}
\equiv M_b,
\label{eq:mean_multiphoton}
\end{equation}
where $N_{\textrm{S}}$ is the total number of excitation pulses during the acquisition, $p_b$ is the probability with which Alice and Bob each independently select basis $b$, which is $0.5$ in our implementation, and \(M_b\) denotes the upper bound on the expected number of multiphoton emissions associated with basis $b$. This bound conservatively assumes that every multiphoton emission is detected. To account for finite-statistics effects, we apply the
Chernoff bound to obtain an upper bound on the number
of multiphoton emissions in each basis,
\begin{equation}
\overline{N}_{\textrm{mp}}^{b}
=M_b+\frac{\beta+\sqrt{\beta^2+8\beta M_b}}{2},
\label{eq:chernoff_bound}
\end{equation}
where $\beta=-\ln(\epsilon_{\textrm{PE}}/2)$ and
$\epsilon_{\textrm{PE}}$ is the total failure probability allocated to the estimation of the multiphoton
contributions, equally divided between the two bases. The upper bound on the phase-error rate is given by
\begin{equation}
\overline{\Phi}^{\textrm{Z}}=
\frac{N_{\textrm{R}}^{\textrm{X}}Q^{\textrm{X}}}
{\underline{N}_{\textrm{R,nmp}}^{\textrm{X}}}
+\gamma^{\textrm{U}},
\end{equation}
where $\gamma^{\textrm{U}}$ is the statistical correction term derived from random sampling without replacement \cite{morrison2023single}, which bounds the deviation between the bit-error rate of the non-multiphoton events in the X basis and the corresponding phase-error rate in the Z basis, with a failure probability of $\epsilon_{\textrm{sec}}/6$. The finite-key rate is then
\begin{equation}
    r = \max(0,l)/t_{\textrm{acq}},
    \label{eq:finite key rate}
\end{equation}
where $t_{\textrm{acq}}$ is the acquisition duration of the finite block so that the result is in bit\,s$^{-1}$.

Extended Data Table~\ref{tab:simulation_parameters_all} summarizes the parameters used in the key rate calculations.\\
\begin{table}
    \captionsetup{name=Extended Data Table}
    \renewcommand{\thetable}{1}
    \centering
    \begin{tabular}{c|c|c}
        Parameter &  935\,nm & 1557\,nm\\
        \hline \hline
         System clock rate $R_0$ & $1.28\,$GHz & $2.50\,$GHz\\
         Antibunching value $g^{(2)}(0)$ & $0.015$ & $0.031$\\
         Mean photon number $\mu$ (per pulse) & $4.95\times10^{-4}$ & $4.71\times10^{-4}$\\
         Mean raw key rate & 269.4\,kbit\,s$^{-1}$ & 633.3\,kbit\,s$^{-1}$\\ 
         Detector efficiency $\eta_\textrm{det}$ & $0.85$ & $0.88$\\
         Transmission of Bob module & $0.50$ & $0.61$\\
         Quantum channel length & $30\,$cm (free space) & $10\,$m (fiber)\\
         Dark counts & $20.0\,$Hz & $9.8\,$Hz\\
         Block size (raw detections) & 16\,Mbit & 165\,Mbit\\
         \hline
         Error reconciliation efficiency $f_{\textrm{EC}}$ & \multicolumn{2}{c}{$1.16$}\\
         Secrecy parameter $\epsilon_{\textrm{sec}}$ & \multicolumn{2}{c}{$10^{-10}$}\\
         Privacy amplification parameter $\epsilon_{\textrm{PA}}$ & \multicolumn{2}{c}{$\epsilon_{\textrm{sec}}/6$}\\
         Parameter estimation failure $\epsilon_{\textrm{PE}}$ & \multicolumn{2}{c}{$2\epsilon_{\textrm{sec}}/3$}\\
         Correctness parameter $\epsilon_{\textrm{cor}}$ & \multicolumn{2}{c}{$10^{-15}$}\\
    \end{tabular}
    \caption{Parameters used in key rate calculations for both wavelengths.}
    \label{tab:simulation_parameters_all}
    \addtocounter{table}{-1}
\end{table}
\newline
\textbf{Security assumptions and limitations}\\*
Owing to the memory and streaming constraints of the AWG, the random sequences are not refreshed during protocol execution but are replayed periodically, with a period of 1024 time bins (800\,ns) at 935\,nm and 10{,}000 time bins (4\,$\mu$s) at 1557\,nm. In a deployed system, an eavesdropper could learn such a sequence from previous repetitions, so the keys distilled here cannot be regarded as secret in the strict sense. Our experiments therefore demonstrate the physical layer of single-photon QKD, i.e.\ photon generation and random state preparation at GHz clock rates. The figures of merit reported in this work (detection rates, QBER, $g^{(2)}(0)$ and the resulting key rates) depend only on the statistics of the prepared states, not on whether the random numbers are fresh. Both sequences were drawn from a quantum random number generator and contain all four BB84 states as well as all 16 transitions between consecutive states with approximately equal frequencies, so that pattern-dependent effects of the finite modulator bandwidth are sampled representatively. The secure key rates thus correspond to those achievable with the same hardware when fresh random numbers are supplied in real time, which requires streaming them to the modulator driver, e.g.\ via FPGA-based pattern generation as used in laser-based GHz QKD systems~\cite{Gruenenfelder2023}. Furthermore, our analysis assumes identical detection efficiencies for the four channels of the passive-basis-choice receiver; channel-to-channel variations would have to be accounted for in a full security proof, e.g.\ by efficiency-mismatch-aware key rate bounds or by attenuating the channels to a common efficiency.

\clearpage
\paragraph{References}
\bibliographystyle{naturemag_noURL}
\bibliography{References_GHz}
\clearpage

\section*{Acknowledgments}
The authors gratefully acknowledge Timm Gao and Daniel A. Vajner for their early contributions to the experimental methodology and measurement software, and Nils D. Kewitz for insightful discussions and valuable suggestions. The authors also thank Imad Limame, Chirag Palekar, and Stephan Reitzenstein for technical support. We further thank Menhir Photonics AG for providing the laser system used for the QKD experiments at 1557\,nm in this work. The authors acknowledge financial support by the German Federal Ministry of Research, Technology and Space (BMFTR) via the project ``QuSecure'' (Grant No. 13N14876) within the funding program Photonic Research Germany, the BMFTR joint projects ``tubLAN Q.0'' (Grant No. 16KISQ087K), NetiQueT (16KIS1912), QuNET+ICLink (Grant Nos. 16KIS1975 and 16KIS1967) and PhotonQ (Grant No. 01N121124B) in the context of the federal government’s research framework in IT-security ``Digital. Secure. Sovereign.'', as well as the Einstein Foundation via the Einstein Research Unit ``Quantum Devices''. H.L., S.L., H.N., and Z.N. acknowledge financial support by the Chinese Academy of Sciences Project for Young Scientists in Basic Research (Grant No. YSBR-112), National Natural Science Foundation of China (Grant No. 12494601), and Quantum Science and Technology–National Science and Technology Major Project (Grant No. 2021ZD0300801). T.H.-L. acknowledges financial support by the BMFTR via the project ``Qecs'' (Grant No. 01N121160). A.P. acknowledges funding by the BMFTR via the project ``Ferro35'' (Grant No. 01N125195). The authors further acknowledge funding by the State of Bavaria. 

\section*{Author Contribution}
K.K. and M.S. performed the quantum key distribution experiments under supervision of M.v.H. and T.H. R.B. and L.R. operated the SPSs. K.K. and M.S. analyzed the experimental data with support by F.S. and performed the key-rate calculations. L.R. designed and fabricated the single-photon source emitting at 935\,nm based on the QD wafer material grown by H.L., S.L., H.N., and Z.N.; J.K. and Y.R. grew the QD wafer material and processed single-photon sources emitting at 1557\,nm under supervision by T.H.-L., S.H., and A.P.; K.K., R.B. and T.H. prepared the paper with inputs from all authors; T.H. conceived and coordinated the research project.

\end{document}